\documentclass[
aps,
pra,
reprint,
amsmath,
floatfix,
nofootinbib
]{revtex4-2}

\usepackage[T1]{fontenc}
\usepackage{newtxtext}
\usepackage{newtxmath}
\usepackage{microtype}

\usepackage{physics}
\usepackage{bm}
\usepackage{graphicx}
\usepackage{placeins}
\usepackage{xcolor}
\usepackage[
colorlinks=true,
linkcolor=blue!55!black,
citecolor=blue!55!black,
urlcolor=blue!55!black,
pdftitle={Dimensional Crossover in Gaussian Speckles and its Topological Consequences},
pdfauthor={Mayank Soni,  Nirmal K. Viswanathan}
]{hyperref}

\begin{document}
	\title{Dimensional Crossover and Polarization Singularities in Gaussian Speckles}
	\author{Mayank Soni}
	\author{Nirmal K. Viswanathan}
	\affiliation{School of Physics, University of Hyderabad, Hyderabad 500046, India}
	
	\begin{abstract}
		We study the crossover in unpolarized Gaussian speckle fields from paraxial to hemispherical regimes using a Gaussian transverse power spectrum controlled by a single parameter $\alpha = \sigma_K^2/k^2$.  Using total intensity statistics, we define an effective dimensionality, $d_{\rm eff}$. It changes smoothly from 2 in the paraxial limit ($\alpha \ll 1$) to 3 in the hemispherical limit ($\alpha \gg 1$). We then track the normalized density of polarization singularities, specifically the $C$-points, across $\alpha$.  From both these bulk parameters the crossover point is found at $\alpha \approx 0.2$. To study the local behavior of polarization singularities, i.e. the correspondence between $C$-points and $C^T$-points, we track nearest-neighbor and Newton-Raphson separation metrics, against a perturbative scaling law. This reveals another crossover point around $\alpha \sim 10^{-2}$, which is much earlier than the bulk ones predict. Around this point, Newton-Raphson separation becomes bimodal, identifying coupled and uncoupled populations of $C$-$C^T$ pairs, with a coupled population persisting even in the hemispherical limit. 
	\end{abstract}
	\maketitle
	
	\section{Introduction}	
	Spatially coherent light when reflected from a rough surface or passed through a diffuser, forms grainy interference patterns. These patterns are referred to as speckle. A standard description of speckle focuses on its intensity distribution, which in the scalar wave interference model follows negative exponential statistics~\cite{goodman2020speckle}. However, such a description neglects the vectorial nature of light and, consequently, its polarization degree of freedom. 
	
	The role of polarization becomes particularly evident when considering polarization-structured illumination, which can give rise to distinct speckle patterns~\cite{kumar2022speckle}. More generally, speckles are vector wavefields whose orthogonal components have spatially varying intensity and phase relationships. These relationships produce a polarization landscape, which is organized by topological defects known as polarization singularities, whose geometry, generation, and dynamics have been extensively reviewed~\cite{dennis2009singular,wang2021polarization,angelsky2023polarization}.
	
	In the paraxial approximation, this polarization landscape is analyzed in a transverse plane using the Stokes parameters. Isolated points of circular polarization, where the orientation of the polarization ellipse is undefined, are called $C$-points. Curves of linear polarization, which separate regions of opposite polarization handedness, are called $L$-lines~\cite{dennis2002polarization}. These features extend out of the transverse plane into the volumetric $C$-lines and $L$-surfaces. In the Gaussian random wavefield model for speckle fields, the spatial density of $C$-points and the relative abundance of their types have been derived analytically~\cite{berry2001polarization,dennis2002polarization}. These statistical predictions have been verified experimentally in optical speckle fields, and rare singularity configurations have been observed~\cite{flossman2008,dupont2015polarized}. The study of random polarization fields exhibits a rich variety of geometrical and topological phenomena, which continue to attract interest~\cite{maxwell2025stochastic, kuznetsov2026mobius}.
	
	Much like the breakdown of paraxial approximation in the focusing of deterministic beams~\cite{richards1959electromagnetic}, the transverse-plane description of polarization becomes insufficient to characterize the polarization landscape in highly divergent speckles. This happens because the longitudinal component of the vector wavefield, \(E_z\), can no longer be neglected.  Under tight focusing, $E_z$ is indeed known to modify vector speckle intensity characteristics~\cite{yang2023vector} and perturb transverse Stokes singularities~\cite{pal2025tight}. Considering the entire vector wavefield, the organizing structures are $C^T$-lines (true circular polarization, $\mathbf{E}\cdot\mathbf{E}=0$) and $L^T$-lines (true linear polarization, \(\Re{\mathbf{E}}\times\Im{\mathbf{E}}=0\)), which exist as curves in the volume~\cite{nye1987wave, berry2001polarization}. $C^T$-points are points of intersection of $C^T$-lines and the transverse plane. 
	
	In the paraxial approximation, the condition for true circular polarization reduces to that for Stokes-parameter-based circular polarization. Motivated by this, the geometrical relationship between $C$ and $C^T$ lines has previously been explored for specific model fields~\cite{berry2013circular}. However, how this relationship evolves as speckle fields transition from the paraxial to the highly divergent regime has, to our knowledge, not been explored. Here, we investigate this crossover and its effect on the correspondence between $C$-points and $C^T$-points.
	
	To study this crossover, a monochromatic wavefield of wavenumber \(k\) is modeled using angular spectrum decomposition:
	\begin{equation}
		\mathbf{E}(\mathbf{r}) =
		\int{
			\mathbf{\tilde{E}}(\mathbf{k}) \, e^{i(\mathbf{k}\cdot\mathbf{r})} \, d\Omega
		}
		\label{eq:angspectrum}
	\end{equation}
	We restrict the spectrum to \(k_z = \sqrt{k^2 - k_x^2 - k_y^2} \geq 0 \) for forward propagating modes.
	Maxwell equations require \(\mathbf{k} \cdot \mathbf{\tilde{E}}=0\), which constrains the polarization of each mode to the plane perpendicular to \(\mathbf{k}\). To control the divergence of the wavefield, we take a transverse power spectrum:
	\begin{equation}
		S(k_x,k_y) = \exp(-\frac{K^2}{\sigma^2_K}),
		\label{eq:pow_spectrum}
	\end{equation}
	\(\sigma_K\) is a parameter controlling the divergence of the wavefield and \(K=\sqrt{k_x^2+k_y^2}\), the transverse wavenumber. Considering an unpolarized wavefield which is cylindrically symmetric, we have azimuthally averaged polarization weights for the components of \(\mathbf{\tilde{E}}\) at transverse wavenumber $K$ as:
	\begin{equation}
		w_x = w_y = \frac{1}{2}\left(1-\frac{K^2}{2k^2}\right),\quad w_z = \frac{K^2}{2k^2},
		\label{eq:pol_weights}
	\end{equation}
	Defining the normalized transverse wavenumber $x = K/k$, the power spectrum becomes $S(x) = \exp(-x^2/\alpha)$, where $\alpha = \sigma_K^2/k^2$.
	
	To turn this deterministic wavefield into a speckle field, each plane wave mode is assigned an independent circular complex Gaussian random amplitude factor. By the Central Limit Theorem, the Cartesian components of $\mathbf{E}$ are circular complex Gaussian random fields, and azimuthal symmetry makes them uncorrelated, and hence independent at a point~\cite{goodman2020speckle}.
	
	The two free parameters of the speckle field, $k$ and $\sigma_K$, define the paraxial regime ($\sigma_K \ll k$) and the maximally divergent hemispherical regime ($\sigma_K \gg k$). Thus, $\alpha$ parameterizes the entire crossover, with the paraxial and hemispherical limits given by $\alpha \ll 1$ and $\alpha \gg 1$, respectively.
	
	The remainder of the paper is organized as follows. In Sec.~\ref{deff}, we introduce the effective dimensionality parameter $d_{\text{eff}}$ from the total intensity statistics. As $\alpha $ increases, $d_{\text{eff}}$ changes from $2$ (far-paraxial) to $3$ (hemispherical), so we take $d_{\text{eff}} = 2.5$ as the crossover point. In Sec.~\ref{nc}, we examine another bulk observable, the normalized $C$-point density $N_C$ (number of $C$-points per wavelength-squared area), identifying its crossover where $N_C$ departs from paraxial scaling. In Sec.~\ref{cct}, we probe the local $C-C^T$ correspondence across $\alpha$ using separation metrics, the local crossover is identified where these certain separation metrics diverge from a far paraxial scaling law. Finally, we contrast these distinct crossover scales and conclude in Sec.~\ref{conclude}. 
	
	\section{Effective Dimensionality}\label{deff}
	For Gaussian random wavefields, the relation between intensity fluctuations and the degree of polarization is known~\cite{setala2004intensity}, and a related measure of dimensionality is the polarimetric dimension~\cite{norrman2017dimensionality}. Here, we define an analogous single-point dimensionality parameter directly from the moments of the total intensity distribution.
	
	Since the electric field components $E_x, E_y, E_z$ are circular complex Gaussian random fields that are independent at any single spatial point, their individual intensity probability density functions follow an exponential distribution:
	\begin{equation}
		f_{I_i}(I) = \frac{1}{\mu_{i}} e^{-I/\mu_{i}}, \quad {i=x,y,z}
		\label{eq:intensity_pdfs}
	\end{equation}
	where \(\mu_{i}\) is the mean intensity \( \langle I_i \rangle \) \cite{goodman2020speckle}.
	Using standard probability theory for the sum of random variables, the total intensity $I_{\text{tot}} = I_x + I_y + I_z$ is governed by the convolution of these individual distributions. 
	
	From Eqs.~\eqref{eq:pow_spectrum}, \eqref{eq:pol_weights}, and the solid-angle Jacobian, we have:
	\begin{equation}
		\begin{aligned}
			\mu_z &= \int_0^1 \exp(-\frac{x^2}{\alpha}) \cdot \left[ \frac{1}{2}x^2 \right] \cdot \frac{x}{\sqrt{1-x^2}} \, dx, \\
			\mu_x &= \int_0^1 \exp(-\frac{x^2}{\alpha}) \cdot \left[ \frac{1}{2} \left(1 - \frac{1}{2}x^2\right) \right] \cdot \frac{x}{\sqrt{1-x^2}} \, dx, \\
			\mu_y &= \mu_x.
		\end{aligned}
		\label{eq:intensity_means}
	\end{equation}
	
	In the paraxial limit, $I_z \to 0$, and the total intensity is the sum of two identical exponential distributions ($I_x, I_y$, Eq.~\eqref{eq:intensity_pdfs}), yielding a Gamma distribution with a shape parameter of 2. Conversely, in the hemispherical limit, all three components contribute equally, yielding a Gamma distribution with a shape parameter of 3 as it is a convolution of three identical exponential distributions (Eq.~\eqref{eq:intensity_pdfs}). 
	
	Drawing on the concept of the number of independent speckle modes $M$ \cite{goodman2020speckle}, the shape parameter of a Gamma distribution can be extracted directly from the ratio of its squared mean to its variance. We define this ratio as the effective dimensionality of the field:
	\begin{equation}
		d_{\text{eff}} = \frac{\mu_{\text{tot}}^2}{\sigma_{\text{tot}}^2} 
		= \frac{(2\mu_x+\mu_z)^2}{2\mu_x^2+\mu_z^2},
		\label{eq:deff}
	\end{equation}
	which is a function of \(\alpha\).
	
	Numerical simulation sweeps of both $k$ and $\sigma_{K}$ independently confirm that $d_{\text{eff}}$ is uniquely parameterized by $\alpha$ (see Appendix~\ref{methods}). As shown in Fig.~\ref{fig:deff}, collapsing the data onto $\alpha$ reveals a continuous transition from the 2D paraxial limit ($d_{\text{eff}}=2$) to the 3D hemispherical limit ($d_{\text{eff}}=3$). This equals the conventional isotropic (full-sphere) value, since including $k_z < 0$ leaves these single-point moments unchanged; figure legends therefore label it  ``isotropic''. From the figure, we identify the crossover point ($d_{\text{eff}} = 2.5$) around $\alpha \approx 0.2$.
	\begin{figure}[tb]
		\centering
		\includegraphics[width=\columnwidth]{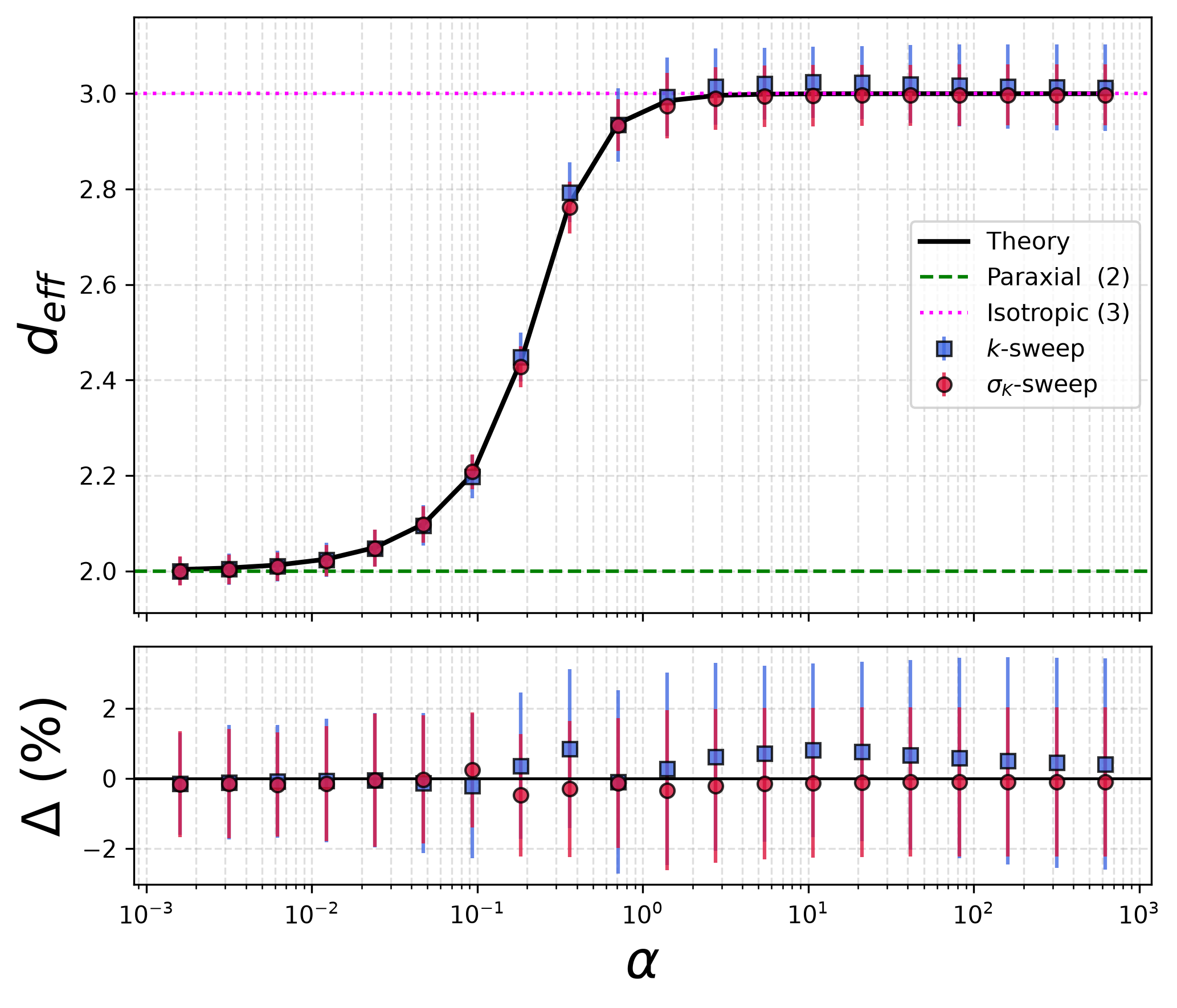}
		\caption{Effective dimensionality plot for varying \(k\) and \(\sigma_{K}\) along with the percentage deviation from Eq.~\eqref{eq:deff}.}
		\label{fig:deff}
	\end{figure}

	\section{Normalized Singularity Density}\label{nc}
	The crossover established by \(I_{\text{tot}}\) and \(d_{\text{eff}}\) also manifests in the topology of the wavefield, through the density of $C$-points, $d_C$. Based on Gaussian random field statistics, Berry and Dennis showed that the density of $C$-points is proportional to the second moment of the transverse power spectrum, \(d_C = \langle K^2 \rangle/2\pi\)~\cite{berry2001polarization, dennis2002polarization}.
	For the paraxial and hemispherical regimes, \(d_C\) has the form,
	\begin{equation}
		d_{C,\text{paraxial}}=\frac{\sigma_{K}^2}{2\pi},\quad 	
		d_{C,\text{hemispherical}}=\frac{3k^2}{10\pi}.
		\label{eq:dc_lims}
	\end{equation}
	
	Similar to how \(\mu_x,\mu_z\) were calculated, our Gaussian spectrum from Eq.~\eqref{eq:pow_spectrum} gives
	\begin{equation*}
		\langle K^2 \rangle = k^2\frac{\mu_2}{\mu_x},
	\end{equation*}
	where
	\begin{equation}
		\mu_2 = 
		\int_0^1 {		
			\exp\left(-\frac{x^2}{\alpha}\right) \cdot 
			\left[ \frac{1}{2} \left(1 - \frac{1}{2}x^2\right) \right] 
			\cdot \frac{x^3}{\sqrt{1-x^2}} \, dx.
		}
	\end{equation}
	To remove the explicit \(k^2\) dependence, we multiply \(d_C\) by \((2\pi/k)^2\), giving the normalized density,  i.e., the number of \(C\)-points per wavelength\(^2\) area:
	\begin{equation}
		N_C = 2\pi \frac{\mu_2}{\mu_x},
		\label{eq:nc}
	\end{equation}
	which is a function of \(\alpha\).
	In the paraxial (\(\alpha\ll1\)) and hemispherical (\(\alpha\gg1\)) limits,
	\begin{equation}
		N_{C,\text{paraxial}} = 2\pi\alpha, \quad N_{C,\text{hemispherical}} = \frac{6\pi}{5}
		\label{eq:nc-lims}
	\end{equation}
	which agrees with Eq.~\eqref{eq:dc_lims}. 
	
\begin{figure}[tb]
		\centering
		\includegraphics[width=\columnwidth]{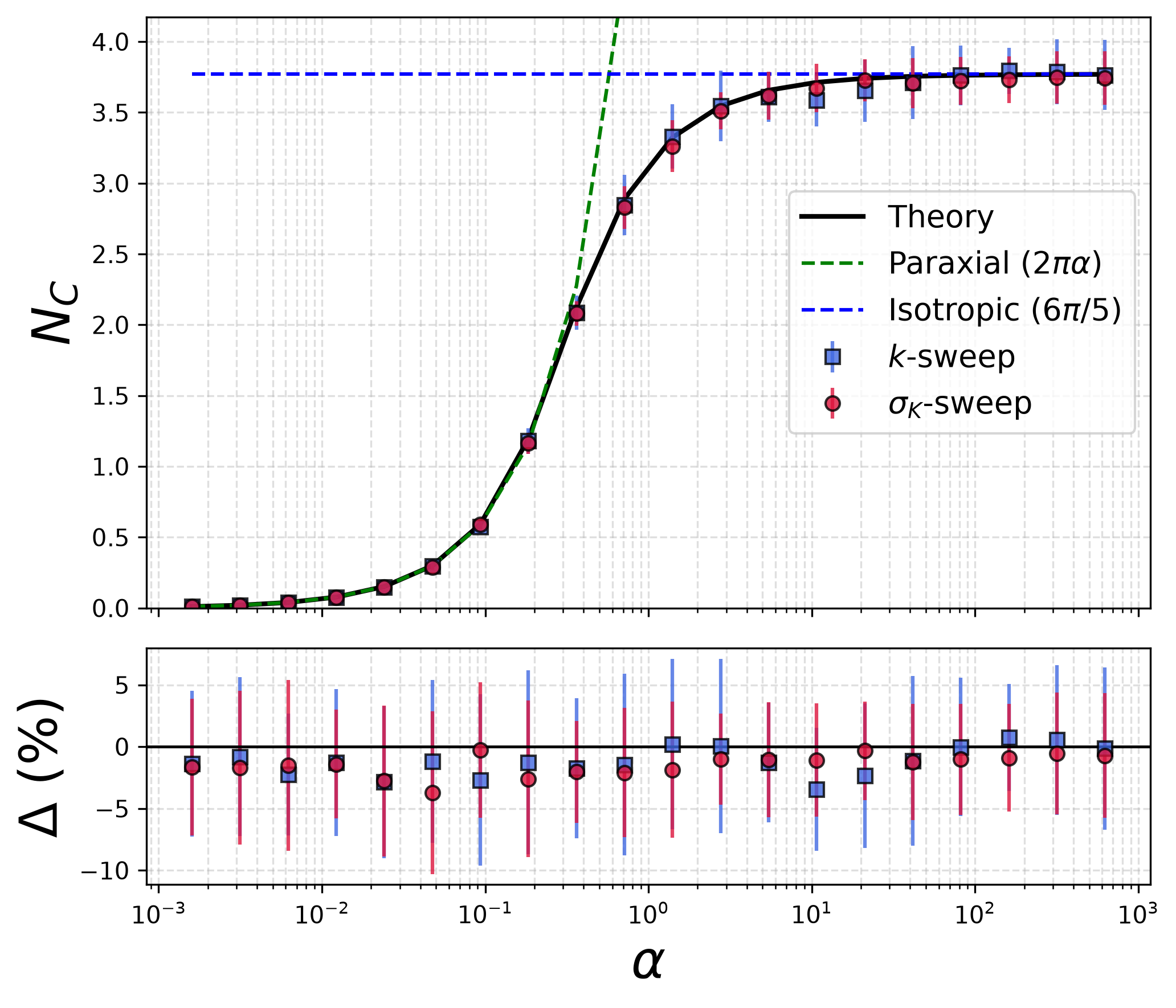}
		\caption{Normalized $C$ point density plot for varying $k$ and $\sigma_K$, shown alongside Eqs.~\eqref{eq:nc},~\eqref{eq:nc-lims}. The percentage deviation of data points from Eq.~\eqref{eq:nc} is also plotted.}
		\label{fig:nc}
	\end{figure}

	Simulation results (Fig.~\ref{fig:nc}), obtained from the same wavefields that reproduced \(d_{\text{eff}}\) in Fig.~\ref{fig:deff}, also agree with Eq.~\eqref{eq:nc} over several orders of magnitude in \(\alpha\). We identify the crossover point where \(N_C\) diverges from the linear paraxial scaling at \(\alpha \approx 0.2\). 
	
	\section{$\mathbf{C}$--$\mathbf{C^T}$ correspondence}\label{cct}
	While both $d_{\text{eff}}$ and $N_C$ describe bulk statistical properties, the correspondence between 2D and 3D singularities is untracked. Mathematically, a $C$-point is defined by 
	\[
	E_\perp^2 = \mathbf{E}_\perp \cdot \mathbf{E}_\perp = E_x^2 + E_y^2 = 0
	\]
	which is equivalent to \(s_1=s_2=0\). Whereas a $C^T$-point requires 
	\[
	\mathbf{E} \cdot \mathbf{E} = E_x^2 + E_y^2 + E_z^2 = 0.
	\]
	Consequently, at the exact spatial location of a 2D $C$-point, the 3D residual evaluates to $E_z^2$.  So we expect the correspondence between $C$ and $C^T$ points to evolve as a function of $\alpha$. 
	
	\subsection{Perturbative Paraxial Scaling} 
	In the highly paraxial regime, $E_z$ acts as a small perturbation. We can approximate the typical spatial separation between $C$ and $C^T$ points ($\ell$) assuming the $C$-point is at the origin and using a first-order Taylor expansion,
	\begin{equation*}
		E_\perp^2(\boldsymbol{\ell}) 
		\approx E_\perp^2(0) + \nabla_\perp (E_\perp^2)\big|_0 \cdot \boldsymbol{\ell} 
		= 2\mathbf{E}_\perp(0) \cdot 
		\big[(\boldsymbol{\ell} \cdot \nabla_\perp)\mathbf{E}_\perp\big]_0
	\end{equation*}
	since $E_\perp^2(0) = 0$ at a $C$-point. Here $\nabla_\perp = \mathbf{\hat{x}}\partial_x + \mathbf{\hat{y}}\partial_y$.
	
	Assuming the longitudinal field varies slowly on this scale such that $E_z^2(\boldsymbol{\ell}) \approx E_z^2(0)$, the condition for a \(C^T\) point yields the balance equation:
	\begin{equation*}
		2\mathbf{E}_\perp(0) \cdot \big[(\boldsymbol{\ell} \cdot \nabla_\perp)\mathbf{E}_\perp\big]_0 + E_z^2(0) \approx 0.
	\end{equation*}
	Isolating the separation distance $\ell = |\boldsymbol{\ell}|$ provides the scaling relationship:
	\begin{equation}
		\ell \sim \frac{|E_z|^2}{|\mathbf{E}_\perp| \, |\nabla_\perp\mathbf{E}_\perp|}.
	\end{equation}
	
	To estimate the typical separation across the random wavefield, we replace each local quantity in the scaling relation by its root-mean-square (RMS) ensemble value. These are set by the spectral moments: 
	\begin{align*}
		\langle |E_z|^2 \rangle &= \mu_z, \\
		\sqrt{\langle |\mathbf{E}_\perp|^2 \rangle} &\propto \sqrt{\mu_x}, \\
		\sqrt{\langle |\nabla_\perp \mathbf{E}_\perp|^2 \rangle}
		&\propto k\sqrt{\mu_2},
	\end{align*} 
	where the last relation follows from the correspondence $\nabla_\perp \rightarrow i\mathbf{K}$, with $\mathbf{K}$ the transverse wavevector. So we have a scaling law for characteristic separation, $\ell_{\text{char}}$, as,
	\begin{equation}
		\ell_{\text{char}} \sim \frac{\mu_z}{k\sqrt{\mu_x \mu_2}} .
	\end{equation}
	
	Normalizing the characteristic separation by the wavelength ($\lambda = 2\pi/k$), we obtain the scaling law for the far paraxial regime:
	\begin{equation}
		\frac{\ell_{\text{char}}}{\lambda} \propto \frac{\mu_z}{\sqrt{\mu_x \mu_2}}.
		\label{eq:taylor_scaling}
	\end{equation} 
	
	\subsection{Separation metrics}
	To track this characteristic separation numerically, we track two different dimensionless separations,
	\begin{enumerate}
		\item \textbf{Spatial nearest-neighbor (NN) distance:} It is denoted by $\mathcal{L}_{\text{NN}} = \ell _{\text{NN}} /\lambda$ where $\ell_{\text{NN}}$ is the distance from a $C$-point to its nearest $C^T$-point. For this, both $C$ and $C^T$-points are found in the transverse plane on a grid. 
		
		\item \textbf{Newton--Raphson (NR) distance:} It is denoted by $\mathcal{L}_{\text{NR}} = \ell_{\text{NR}}/\lambda$ where $\ell_{\text{NR}}$ is the distance from a $C$-point to the $C^T$-point reached by a NR root-finder solving $\mathbf{E}\cdot\mathbf{E}=0$. 
	\end{enumerate}
	
	Since NR operates via successive first-order Taylor linearizations, the exact approximation behind Eq.~\eqref{eq:taylor_scaling}, it naturally converges to the local $C^T$ partner whenever the $C$-point resides within its basin of attraction. However, if no nearby root supports a local basin, NR overshoots until it is captured by a distant $C^T$-point. This also motivates a baseline $\mathcal{L}_{\text{Rand}}$, defined as the distance traveled by the same NR solver when initialized at a random point in the transverse plane.
	
	\subsection{Crossover Regimes}	
	\begin{figure}[b]
		\centering
		\includegraphics[width=\columnwidth]{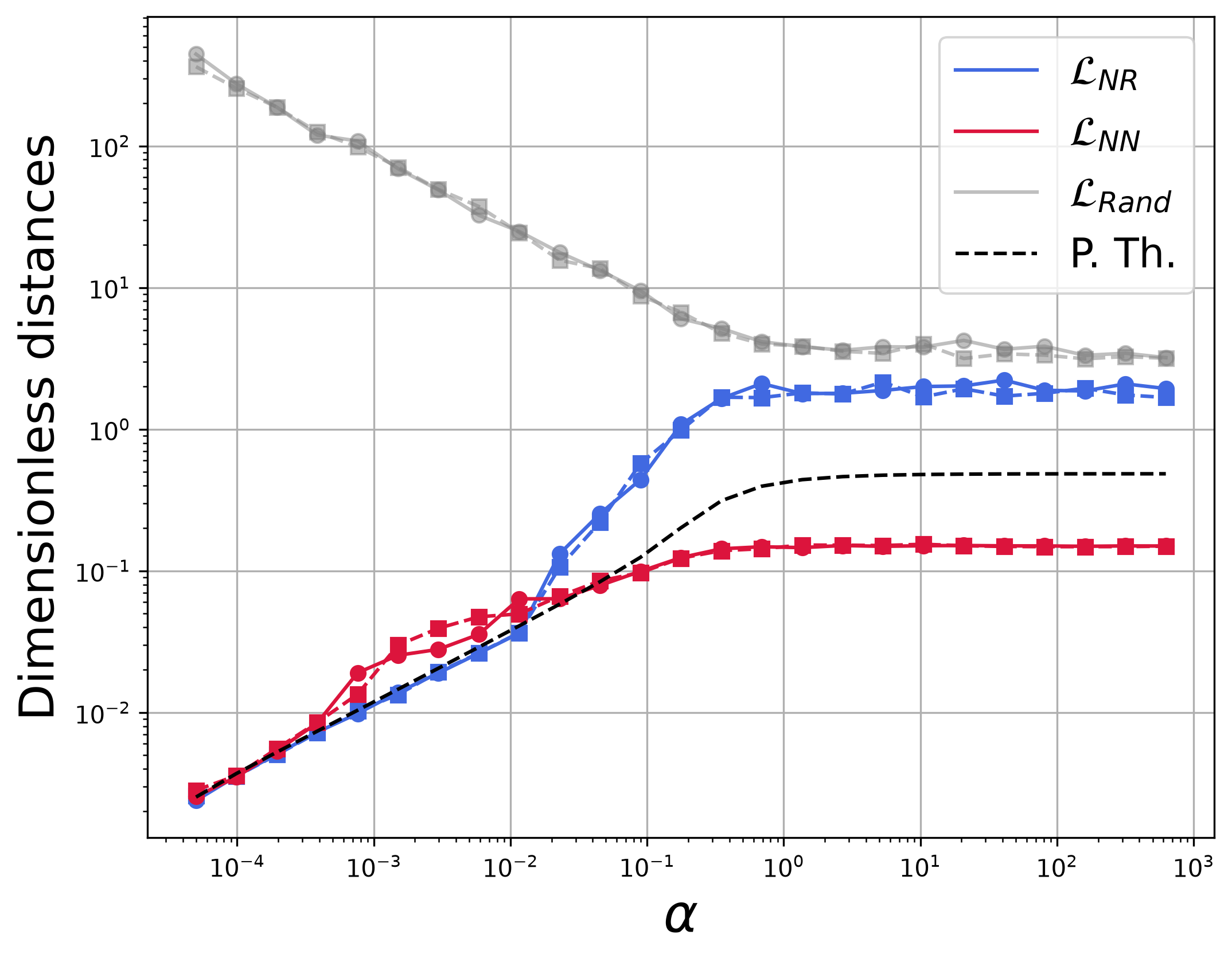}
		\caption{Log-Log plot of median of realization means of \(\mathcal{L}_{\text{Rand}}\), \(\mathcal{L}_{\text{NR}}\) and \(\mathcal{L}_{\text{NN}}\) against \(\alpha\). Perturbative Theory ('P.Th.') line is Eq.~\eqref{eq:taylor_scaling} with a proportionality constant of $0.375$. Square and circle datapoints are from \(k\) and \(\sigma_K\) sweeps respectively.}
		\label{fig:medians}
	\end{figure}
	
\begin{figure*}[t]
		\centering
		\includegraphics[width=\textwidth]{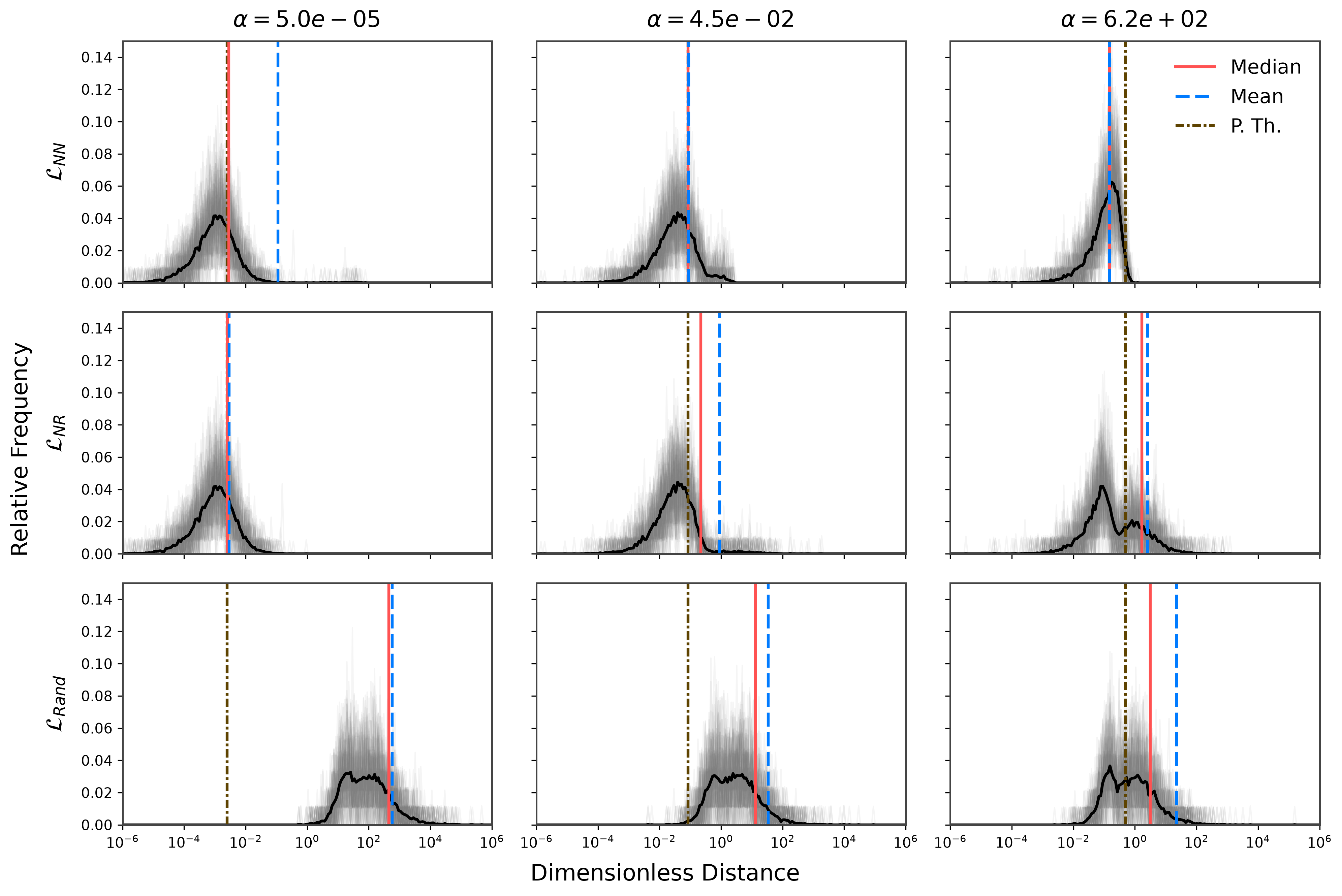}
		\caption{
			Log-binned histograms of $\mathcal{L}_{\text{Rand}}$, $\mathcal{L}_{\text{NR}}$, and $\mathcal{L}_{\text{NN}}$ at $\alpha=5\times10^{-5}$ (left), $\alpha=4.5\times10^{-2}$ (center), and $\alpha=6.2\times10^2$ (right).  Grey lines show individual realizations; black is the aggregated histogram, vertical lines mark the median (red), mean (blue), and Eq.~\eqref{eq:taylor_scaling} with proportionality factor $\approx 0.375$ (brown).
		}
		\label{fig:pmfs}
	\end{figure*}

	For each numerical realization of a wavefield, we compute the mean of each separation metric across different \(C\) points. At a particular \(\alpha\), to get the typical scale of these means we take the median over all realizations. The mean of means is not considered as it is sensitive to rare events. Across \(\alpha\), these separations again show the paraxial to hemispherical crossover (see Fig.~\ref{fig:medians}). To get a more detailed perspective, we also investigate the log-binned histograms of the separation metrics at three values of \(\alpha\) (see Fig.~\ref{fig:pmfs}). 
	
	In the far-paraxial regime (\(\alpha < 5\times10^{-4}\)), \(\mathcal{L}_{\text{NN}}\) and \(\mathcal{L}_{\text{NR}}\) both scale as predicted by Eq.~\eqref{eq:taylor_scaling} (which is $\sim \sqrt{\alpha}$ here), with an empirically fitted proportionality constant $\approx 0.375$. \(\mathcal{L}_{\text{Rand}}\) is orders of magnitude higher than both, confirming that $C$-points possess nearby, local $C^T$ partners. This regime contains the left column of Fig.~\ref{fig:pmfs} which is at $\alpha = 5\times 10^{-5}$. All three distributions are unimodal and $\mathcal{L}_{\text{NN}}, \mathcal{L}_{\text{NR}}$ peak near the perturbative prediction. The faint grey tail in $\mathcal{L}_{\text{NN}}$ appears where $\mathcal{L}_{\text{Rand}}$ is active; this reflects forced pairings of $C$-points to the nearest available distant $C^T$-point when the local partner is either missed by the grid or does not exist. This is also why the mean (blue dashed line) is shifted to the right for $\mathcal{L}_{\text{NN}}$. In contrast, $\mathcal{L}_{\text{NR}}$ does not have such a tail because it discards $C$-points which do not meet the convergence threshold for a $C^T$-point within 20 iterations.
	
	When \(5\times10^{-4} < \alpha < 10^{-2}\), $\mathcal{L}_{\text{NR}}$ continues to follow the theoretical scaling, while $\mathcal{L}_{\text{NN}}$ deviates upward in Fig.~\ref{fig:medians}. We attribute this to C-points without a detected local $C^T$ partner: $\mathcal{L}_{\text{NN}}$ pairs each of them with a distant $C^T$ point, whereas $\mathcal{L}_{\text{NR}}$ excludes those for which NR fails to converge. Note that up to this regime, both singularity densities remain low and nearly equal. However, this equality breaks down at higher $\alpha$, as shown by comparing the normalized density of $C^T$-points, $N_{C^T}$, against $N_C$ (see Appendix~\ref{app:nct}).
	
	Around $\alpha \sim 10^{-2}$, $\mathcal{L}_{\text{NR}}$ rises \textit{above} $\mathcal{L}_{\text{NN}}$, meaning the spatially nearest $C^T$-point is not necessarily the one the NR algorithm finds. $\mathcal{L}_{\text{NR}}$ also sharply diverges from Eq.~\eqref{eq:taylor_scaling}, signaling that for a subset of $C$-points, the NR search converges outside the local basin. This happens because escaping trajectories converge more often as
	the $C^T$ density rises, reaching unrelated $C^T$-points within
	the 20-iteration limit. This is also reflected in the falling random baseline $\mathcal{L}_{\text{Rand}}$, since denser $C^T$-points make convergence from a random starting position easier within fixed iterations. The central column in Fig.~\ref{fig:pmfs} shows this coincides with $\mathcal{L}_{\text{NR}}$ becoming bimodal, identifying two populations: a local-pairing population (aligned with $\mathcal{L}_{\text{NN}}$) and a non-local pairing population (aligned with $\mathcal{L}_{\text{Rand}}$). The density reasoning also applies to $\mathcal{L}_{\text{NN}}$ as the non-local pairings which were skewing its distribution now have a milder effect because the nearest unrelated $C^T$-points now lie much closer.  Because of these changes, we identify the crossover point as $\alpha \sim 10^{-2}$.
	
	As $\alpha$ grows further, stronger $E_z$ shifts a larger fraction of $C$-points from the local coupled peak into the non-local uncoupled peak, pulling $\mathcal{L}_{\text{NR}}$ upward toward $\mathcal{L}_{\text{Rand}}$; unlike Euclidean nearest-neighbor matching, NR trajectories escaping a local basin overshoot and land in an unrelated $C^T$ basin. Meanwhile, the growing excess of $C^T$-points keeps $\mathcal{L}_{\text{NN}}$ low and merges its residual tail into the main unimodal peak (Fig.~\ref{fig:pmfs}, right column).
	
	At $\alpha \gg 1$ (the hemispherical limit), all three measures saturate with $\mathcal{L}_{\text{NN}} < \mathcal{L}_{\text{NR}} < \mathcal{L}_{\text{Rand}}$. The strict inequality $\mathcal{L}_{\text{NR}} < \mathcal{L}_{\text{Rand}}$ confirms that $C$-points do not act as fully random seeds. This happens because, even in the hemispherical regime, the intensity distribution of $E_z$ remains exponential [Eq.~\eqref{eq:intensity_pdfs}] which peaks at zero. So regions where $|E_z|^2$ is locally small naturally persist. These pockets continue to host coupled $C-C^T$ pairs, sustaining the bimodality in $\mathcal{L}_{\text{NR}}$. 
	
	\section{Conclusion}\label{conclude}
	In this work, we have studied how the paraxial to hemispherical crossover in Gaussian speckles organizes in distinct ways. The entirety of this crossover was captured by a single parameter \(\alpha\). This happens because it controls the spread of the transverse power spectrum, giving the paraxial and hemispherical limits as \(\alpha \ll 1\), \(\alpha \gg 1\) respectively. 
	
	We showed that \textit{when} the crossover occurs depends on the observable of interest. For bulk intensity and transverse density metrics, $d_{\text{eff}}$ and $N_C$, the transition takes place near $\alpha \approx 0.2$. In contrast, nonparaxiality disrupts the $C-C^T$ correspondence much earlier, around $\alpha \sim 10^{-2}$ ($\sigma_K/k \sim 0.1$), when $\mathcal{L}_{\text{NR}}$ departs from perturbative scaling [Eq.~\eqref{eq:taylor_scaling}] and splits into a bimodal distribution. Interestingly, a coupled sub-population still persists even in the hemispherical limit, which we attribute to the exponential intensity distribution of $I_z$ [Eq.~\eqref{eq:intensity_pdfs}] which creates small-$I_z$ regions.
	
	These results show that bulk paraxiality metrics severely overestimate the regime in which 2D Stokes singularities faithfully proxy true 3D singularities. While Eq.~\eqref{eq:taylor_scaling} captures the far-paraxial separation, deriving an analytical theory for correspondence across $\alpha$ and the relative weights of the coupled and uncoupled populations in $\mathcal{L}_{\text{NR}}$ remains an open problem. Extending this single-parameter framework to distinguish $C$-point morphologies and track full 3D $C$-line and $C^T$-line correspondence across $\alpha$ would further clarify the effects of nonparaxiality in random wavefields.
	
	\appendix		
	\section{Numerical Methods}\label{methods}
	All simulations were performed using VectorWaves~\cite{soni2026vectorwaves}. Wavefields were constructed by discretization of the angular spectrum representation in Eq.~\eqref{eq:angspectrum} via a Fibonacci lattice of 10,000 modes on the forward hemisphere. Each mode was assigned an amplitude proportional to the square root of the power spectrum Eq.~\eqref{eq:pow_spectrum}. To ensure Gaussian statistics, each mode receives a random normal complex amplitude factor as well as a uniform random phase factor via NumPy's random number generator. The polarization of each mode was defined as a random linear polarization vector in the plane perpendicular to its wavevector, making the overall wavefield unpolarized. For paraxial beams, a uniform hemisphere lattice wastes most modes outside the spectral support, so the sampling region is first calibrated to a cone of half-angle five times the power-weighted RMS divergence, and the wavefield is constructed again.
	
	Using NumPy's RNG, independent realizations were generated for the $k$ (fixed $\sigma_K = 1$) and $\sigma_K$ (fixed $k = 2\pi$) sweeps. $d_\text{eff}$ and $N_C$ were computed together from the same wavefields, each averaged over 25 realizations. The electric field was evaluated on a grid centered at $(0,0,10)$ in simulation units, with area and resolution sufficient to capture $\sim 10^4$ speckle grains for $d_\text{eff}$ and $\sim 300$ $C$-points for $N_C$.
	
	While $d_\text{eff}$ follows directly from the intensity statistics of each realization, $C$-point detection used a multi-step algorithm. Normalized Stokes parameters $s_1$ and $s_2$ were extracted from the electric field data, and grid cells where both simultaneously change sign were identified. A plane fit within each candidate cell provided an initial guess, from which a Newton-Raphson solver ran for 20 iterations. Points were classified as confident only if they converged to $\sqrt{s_1^2 + s_2^2} < 10^{-6}$. Field evaluations for singularity detection were performed in double precision; intensity statistics used single precision.
	
	$C^T$-point detection followed the same pipeline applied to $\text{Re}(\mathbf{E}\cdot\mathbf{E})$ and $\text{Im}(\mathbf{E}\cdot\mathbf{E})$ instead of $s_1, s_2$. The convergence threshold was set to $10^{-6}$ times the mean intensity, since $\mathbf{E}\cdot\mathbf{E}$ is not normalized. $\mathcal{L}_{\text{NN}}$ was computed as the nearest-neighbor distance from each confident $C$-point to the set of confident $C^T$-points. $\mathcal{L}_{\text{NR}}$ and $\mathcal{L}_{\text{Rand}}$ were obtained by seeding the $C^T$ Newton-Raphson solver from $C$-point positions and random positions respectively. Each $\alpha$ value received 100 realizations for the $C$--$C^T$ statistics, as the coupling distances showed higher variance across realizations than the bulk statistics (see Fig.~\ref{fig:pmfs}).
	
	\section{Normalized $C^T$-Point Density}\label{app:nct}
\begin{figure}[h]
		\centering
		\includegraphics[width=\columnwidth]{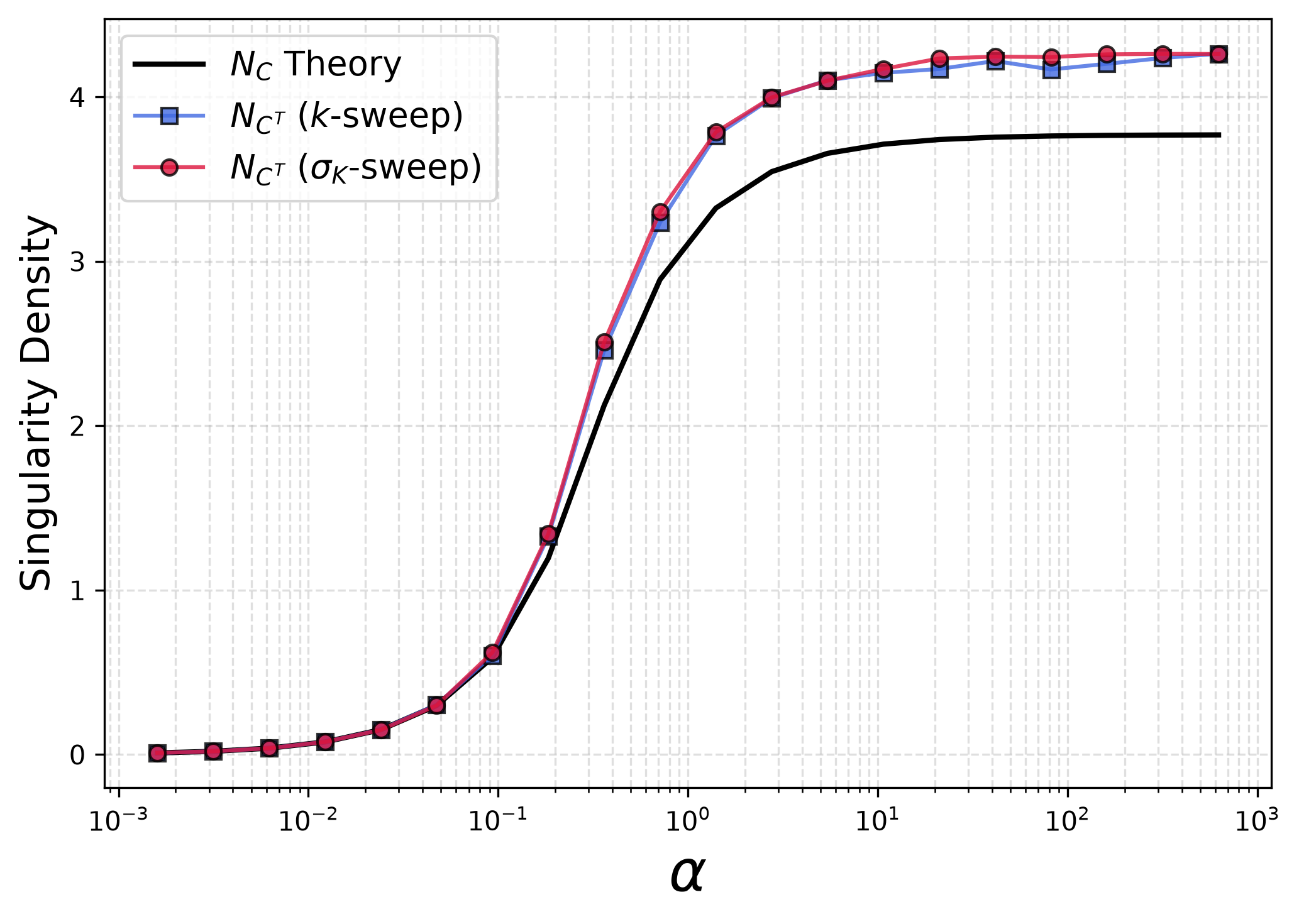}
		\caption{Normalized $C^T$-point density plot for varying k, \(\sigma_{K}\) shown alongside the $N_C$ curve of Eq.~\eqref{eq:nc}.}
		\label{fig:nct}
	\end{figure}

	To justify the density asymmetry invoked in Sec.~IV, $N_{C^T}$ was evaluated from the same realizations as $N_C$ (Appendix~\ref{methods}). Both $k$- and $\sigma_K$-sweeps fall onto a single curve in $\alpha$, with $N_{C^T}$ matching $N_C$ closely throughout the paraxial regime (Fig.~\ref{fig:nct}). Around $\alpha \approx 0.2$, coinciding with the bulk crossover in $d_{\text{eff}}$ and $N_C$, $N_{C^T}$ grows faster than $N_C$ and saturates higher at $\approx 4.2$ in the hemispherical limit. This agrees with monochromatic radiation $C^T$-point density of Berry and Dennis, normalized to wavelength$^2$ area ($\approx 4.16$)~\cite{berry2001polarization}. At large $\alpha$, the excess $N_{C^T}>N_C$ rules out one-to-one pairing, and the high density of $C^T$ points shortens the distance to unrelated neighbors.

	\FloatBarrier
	\bibliographystyle{apsrev4-2}
	\bibliography{references}
\end{document}